\documentclass[pdflatex,sn-mathphys-num]{sn-jnl}

\usepackage{graphicx}%
\usepackage{multirow}%
\usepackage{amsmath,amssymb,amsfonts}%
\usepackage{amsthm}%
\usepackage{mathrsfs}%
\usepackage[title]{appendix}%
\usepackage{xcolor}%
\usepackage{textcomp}%
\usepackage{manyfoot}%
\usepackage{booktabs}%
\usepackage{algorithm}%
\usepackage{algorithmicx}%
\usepackage{algpseudocode}%
\usepackage{listings}%

\theoremstyle{thmstyleone}%
\theoremstyle{thmstyletwo}%

\theoremstyle{thmstylethree}%

\newcommand{\sNN}{$\sqrt{s_{\mathrm{NN}}}=2.42~\mathrm{GeV}$}

\begin{document}

\title[Impact of electromagnetic interaction on spectra of charged pions]{Impact of electromagnetic interaction on spectra of charged pions generated in thermal model of few-GeV heavy-ion collisions}


\author*[1]{\fnm{Szymon} \sur{Harabasz}}\email{szymon.harabasz@ijclab.in2p3.fr}
\affil*[1]{\orgname{Université Paris-Saclay, CNRS/IN2P3, IJCLab}, \orgaddress{\city{Orsay}, \postcode{91405}, \country{France}}}

\abstract{In heavy-ion collisions at energies of a few GeV, hadronic matter with high baryochemical potential $\mu_\mathrm{B}$ is formed after stopping of incoming nucleons in the collision region.
This baryon-rich matter has positive net electric charge, interaction with which has a noticeable effect on spectra of charged particles. 
A proper description of this effect in models is necessary to describe experimental data.
Based on the output from the THERMal heavy IoN generATOR 2 (THERMINATOR 2), which encompasses positions and momenta at the freeze-out of all particles in a single event, it is possible to implement a fully dynamical solver for the equations of motion of particles interacting through the Liénard–Wiechert potential.
In this way, modifications of the spectra with respect to the case without the electromagnetic interaction can be reproduced reasonably well.
Pion spectra modified by electromagnetic interaction are sensitive to the charge density and thus the size of the system at the freeze-out.
}




\maketitle
\section{Introduction}
\label{intro}
Heavy-ion collisions are a valuable tool for studying in the laboratory the properties of strongly interacting matter at extreme temperatures and densities. 
Important control parameters of such experiments are the system size (depending on the species of colliding ions and the impact parameter) and the center-of-mass collision energy.
By varying them, different regions of the conjectured QCD phase diagram are explored.
However, there are also other effects, whose magnitude changes with collision energy and system size.
One of them is the electromagnetic (EM) interaction of single particles with the bulk of the matter.
At energies of the order of $\sqrt{s_{\mathrm{NN}}}=1-2~\mathrm{GeV}$ ("center-of-mass energy per pair of colliding nucleons"), incoming nucleons are significantly decelerated in the interaction region at the initial stage, and the \textit{fireball} formed in this way has a large positive net electric charge.
An earlier study \cite{Cebra:2r014sxa} found that the estimated value of the Coulomb potential at $\sqrt{s_{\mathrm{NN}}}=17.3~\mathrm{GeV}$ is approximately three times lower than at $2.3~\mathrm{GeV}$ and that there is a similar trend in the ratio of net protons at mid-rapidity to the number of nucleons participating in the collision.

At $\sqrt{s_{\mathrm{NN}}}$ an order of 10~GeV and higher, the effect of electromagnetic interaction is practically negligible since the fireball, dominated by particles that are newly produced in pairs, is practically electrically neutral. 

This effect can be observed in the spectra of charged particles produced in heavy-ion collisions.
Particles with positive charge are shifted to higher energies and momenta as a result of an overall repulsion by the positively charged fireball.
Negatively charged ones are shifted to lower energies and momenta due to an overall attraction.
The average energy of the interaction is much smaller than typical kinetic energies of particles produced in heavy-ion collisions.
Thus, the lightest particles, pions, for which the effect is still appreciable, are usually studied. 

The experimental observations made at Bevalac \cite{Benenson:1979cv,Nagamiya:1981sd,Sullivan:1982dm}, SIS18 \cite{Muentz:1998odc,Wagner:1997sa,FOPI:2005tyo}, AGS, RHIC \cite{Cebra:2014sxa,E877:1999qdc}, and SPS \cite{NA44} have been interpreted theoretically through electromagnetic interactions \cite{Libbrecht:1979tu,Gyulassy:1980xb,BaoanLi:1995bb,Baym:1996wk,Barz:1997su,Ayala:1997aa,Ayala:1998gu}. The authors of \cite{Rybicki:2006qm,Ozvenchuk:2019cve} studied the influence of charged spectators moving with relativistic velocities on spectra of pions produced in peripheral collisions at SPS.
More recently, HADES extended this study with \sNN collisions due to high statistics of the measured data and good acceptance at low momentum \cite{HADES:2020ver}.
By making the formalism used to fit the spectra more consistent than in previous studies, the effective "Coulomb-like" potential energy parameter of the interaction has been significantly reduced \cite{HADES:2022mwn}.

A way to give meaning to the experimental $\frac{d^2N}{dp_\mathrm{T}dy}$
or $\frac{1}{m^2_\mathrm{T}}\frac{d^2N}{dm_\mathrm{T}dy}$ spectra of pions is to fit them with a function resulting from the Boltzmann distribution; see, e.g., \cite{HADES:2020ver}.
However, the interpretation is not unambiguous.
In collisions at a few GeV, at least two Boltzmann components are needed to reproduce the shape of the pion spectra, with different inverse slope parameters $T$.
The parameters themselves are affected by the blue shift due to the radial expansion of the particle source and by the feed-down from resonance decays, so they cannot be directly interpreted as the temperature.
Such fits are still useful for extrapolating the particle yield outside the phase space region covered by a detector acceptance.
To formulate a more detailed understanding of pion spectra, it is impractical to include the radial expansion and the feed-down from resonance decays in a simple $\chi^2$ minimization procedure.
An alternative is to simulate particle production in a Monte Carlo event generator, where radial expansion and resonance decays can be easily implemented.
In such calculations, parameters characterizing thermodynamics, geometry, and expansion of the system are provided as input and validated by comparing the output with the experimental data.
 This approach has been used with HADES \sNN data \cite{Harabasz:2020sei,Harabasz:2022rdt} using thermodynamic parameters based on a statistical hadronization fit to the particle yields.
Given the simplicity of the model, the agreement with the experimental data was fair, but there was a clear qualitative difference between the model and the data at low $m_\mathrm{T}$ due to neglecting the electromagnetic interaction in the former. 

In this work, the output of the event generator serves as an initial condition for a numerical solver of equations of motion with mutual interaction between particles due to the Liénard–Wiechert potential \cite{Lienard,Wiechert}.

\section{Formalism and Implementation}
\label{sec:formalism}
A dynamic model is used to describe the modification of particles' spectra due to their electromagnetic interaction with other constituents of the positively charged fireball.
Particles are generated at the freeze-out in THERMINATOR and propagated for a given time in their mutual electromagnetic field.
The field superposition principle is applied. 
The particles are considered point-like, with an exception described below.

The electric field of a point-like particle in arbitrary motion can be expressed, following the notation from \cite{griffiths2023introduction}, as
\begin{equation}
    \mathbf{E}(\mathbf{r}, t)=\frac{q}{4\pi\epsilon_0}\frac{\mathcal{R}}{(\mathbf{\mathcal{R}}\cdot\mathbf{u})^3}
    \left[
    \left(c^2-v^2\right)\mathbf{u}+\mathbf{\mathcal{R}}\times\left(\mathbf{u}\times\mathbf{a}\right)
    \right],
\end{equation}
while the magnetic field is
\begin{equation}
    \mathbf{B}(\mathbf{r}, t)=\frac{1}{c}\hat{\mathbf{\mathcal{R}}}\times\mathbf{E}(\mathbf{r}, t).
\end{equation}
In the above formulas, the vector $\mathbf{\mathcal{R}}$ points from the observation point $\mathbf{r}$ to the position of the source particle at the retarded time $\mathbf{w}(t_r)$,
\begin{equation}
    \mathbf{\mathcal{R}} = \mathbf{r} - \mathbf{w}(t_r).
\end{equation}
The symbol $\mathbf{u}$ is defined by
\begin{equation}
    \mathbf{u} = c\hat{\mathbf{\mathcal{R}}}-\mathbf{v}.
\end{equation}
Furthermore, $q$ is the charge of the source particle, $\mathbf{v}$ is its velocity vector ($v$ its speed) and $\mathbf{a}$ 
is its acceleration.
The speed of light is $c$, and $\epsilon_0$ is the vacuum permittivity.
The unit vector in the direction of $\mathbf{x}$ is denoted by $\hat{\mathbf{x}}$.

The retarded time $t_r$ is defined as the time coordinate of the (unique) point on the past trajectory of the source particle, which is connected to the observation point by a light-like interval,
\begin{equation}
    \left|\mathbf{r}-\mathbf{w}(t_r)\right|=c(t-t_r).
\end{equation}
This makes the formalism very convenient for a computer simulation.
It is sufficient to keep in the computer memory all the past trajectories of charged particles generated in a given event. 
In heavy-ion collisions at energies where the "Coulomb" effect plays an important role, there are only a few hundred such particles. 
In practice, trajectories are stored for discrete time steps.

The force acting on a particle of interest at $(\mathbf{x}, t)$ is
\begin{equation}
    \mathbf{F}=q'\left(\mathbf{E}(\mathbf{x}, t) + 
    \mathbf{v}'\times\mathbf{B}(\mathbf{x}, t)\right),
\end{equation}
where $q'$ and $\mathbf{v}'$ are the charge and velocity of this particle. 

To reduce instability due to discrete time steps, a Verlet-like scheme is used for position and momentum updates from time step $n$ to $n+1$, which can be expressed as
\begin{equation}
    \mathbf{x}_{n+1} = \mathbf{x}_n + \mathbf{v}_n\Delta t + \mathbf{a}_n\frac{\Delta t^2}{2}
\end{equation}
for position and
\begin{equation}
    \mathbf{p}_{n+1}=\mathbf{p}_n+\frac{\mathbf{F}_n+\mathbf{F}_{n+1}}{2}\Delta t
\end{equation}
for momentum. 
The magnetic part of $\mathbf{F}_{n+1}$ depends on $\mathbf{v}'_{n+1}$.
Therefore, it is estimated as
\[
{\bf F}_{n+1}={\bf F}_{n+1,{\bf v}_n}
+q'({\bf v}'^*-{\bf v'}_n)\times {\bf B}_{n+1},
\]
where ${\bf F}_{n+1,{\bf v}_n}$ is the force at step $n+1$ calculated using velocity at step $n$, and the estimated velocity ${\bf v}'^*$ is obtained from the estimated momentum
\[
{\bf p}^*=\mathbf{p}_n+\frac{\mathbf{F}_n+\mathbf{F}_{n+1,\mathbf{v}_n}}{2}
\Delta t.
\]
After the momentum update, the energy is adjusted to
\begin{equation}
    E_{n+1} = \sqrt{\mathbf{p}_{n+1}^2+m^2}
\end{equation}
where $m$ is the rest mass of the particle. 
In this way, particle velocities $\beta:=\frac{v}{c}=\frac{p}{E}$ never exceed the speed of light.

To prevent large momentum kicks due to the interaction of point-like particles at arbitrarily small distances, two strategies are used.
First, below a distance $a$ (an adjustable parameter, currently 1 fm) from a source measured in its rest frame, the field is that of a charged ball with the same radius $a$ (that is, it grows linearly with distance).
Second, for groups of particles that are close to each other, interactions within a group occur in small sub-steps of a standard time step.
The interaction between particles of such a close group at the time sub-steps is purely Coulomb.
The closeness criterion and the number of sub-steps within one time step are driven by the desired accuracy, which also is an adjustable parameter.

\section{Application to an Event Generator}
The formalism described above is applied to particles produced with THERMal heavy IoN generATOR 2 (THERMINATOR 2) \cite{Chojnacki:2011hb}, recently extended with a Siemens-Rasmussen-type radial expansion \cite{Harabasz:2020sei} and the empirically adjusted spheroid (rather than spherical) shape of the system in position and momentum spaces \cite{Harabasz:2022rdt}.

The event generator requires input parameters describing the thermodynamics of the system (temperature, chemical potentials), its radial expansion (Hubble-like constant, eccentricity of the spheroid in the momentum space) and its geometry (size, eccentricity of the spheroid in the position space).
It follows the \textit{single freeze-out} concept, according to which the chemical and kinetic freeze-out coincide and occur simultaneously for all particle species. 
Thermodynamic parameters are determined in the framework of the Statistical Hadronization Model (SHM), by ratios of yields of different particle species measured in the experiment. 
With a fixed temperature, the size of the system is related to the absolute values of particle yields. 
The radial expansion parameters are then fixed by grid search to minimize the discrepancy in the selected momentum distributions between the model and the experimental data.
Position-space eccentricity should in principle be constrained by femtoscopic radii, but only a rudimentary approach has been implemented so far \footnote{
A distribution of particle pairs over their
relative momentum is built with a weight representing quantum correlations of non-interacting particles;
the width of the distribution is then translated to femtoscopic radii.
}.
In this picture, particles emerge at the freeze-out from the strongly interacting medium existing before it.
However, the charges carried by the particles cannot appear instantaneously if the charge conservation should not be violated.
The charge of the medium before the freeze-out can be a source of electromagnetic force acting on the particles after the freeze-out.
To account for this, at least approximately, the trajectories of \textit{primordial} particles (i.e., not decay products) are extrapolated to times before the freeze-out, using the velocity of the fluid at their initial positions. 
If such an extrapolation reached too early times, it would lead to a shrinking fireball before it starts to expand.
To prevent this, before a given time (an adjustable parameter, here 5 fm/$c$ earlier than the freeze-out), the extrapolated particle trajectories are set to rest.
However, it has been checked that the latter has very little impact on the final spectra.

\subsection{Spectator Charges}
The thermal parameters for the current THERMINATOR simulation have been adjusted to particle yields measured at HADES in the 10\% most central Au+Au collisions. 
The assumed number of protons, including those bound in light fragments (in total 124), is in good agreement with the mean number of nucleons participating in these collisions (303), estimated using Glauber Monte Carlo \cite{HADES:2017def,Miller:2007ri,Loizides:2014vua}, assuming that the proton-to-neutron ratio for participants is roughly the same as in the Gold nucleus.
This mean number of proton participants is only 78\% of all protons in two Gold nuclei, and the rest of the positive electric charge is contained in spectator matter.

To account for it, the same implementation of Glauber Monte Carlo \cite{Loizides:2014vua} is used to simulate spectators.
First, a relation between the impact parameter and the mean number of participants is established.
In THERMINATOR, the total electric charge of the fireball in each event is a random number, since the actual multiplicity of each particle species is drawn from the Poisson distribution with the mean given by the thermal parameters.
This total charge is considered equal to the number of participant protons.
Based on this number, a concrete value of the impact parameter is selected from the previously established relation.
For this impact parameter, in turn, the positions of the spectator nucleons are sampled using the Glauber Monte Carlo.
They contribute to the Liénard-Wiechert solver as additional source charges, moving along the $z$ axis with velocities corresponding to the projectile and the target in the center-of-mass frame (here $\beta_\mathrm{spec}=0.63$).
However, for simplicity, their momentum is not allowed to change in the solver, and their trajectories remain straight lines.

The implementation has been checked for numerical stability and whether it has been running for a sufficiently long simulation time.
The former has been tested by varying the length of time steps, and the latter by varying the total number of steps.
Although electromagnetism is a "long-range" interaction whose effect should in principle be integrated up to infinity, in practice the force between particles becomes very small compared to the initial momenta after a certain time when the particles are far away from each other.
For definiteness, the following checks are based on THERMINATOR events generated with one of the parameter sets discussed later in the context of comparison to experimental data, namely the one with $T=70.3~\mathrm{MeV}$, see Table \ref{tab:params}.

\begin{figure*}
\resizebox{0.99\textwidth}{!}{%
  \includegraphics{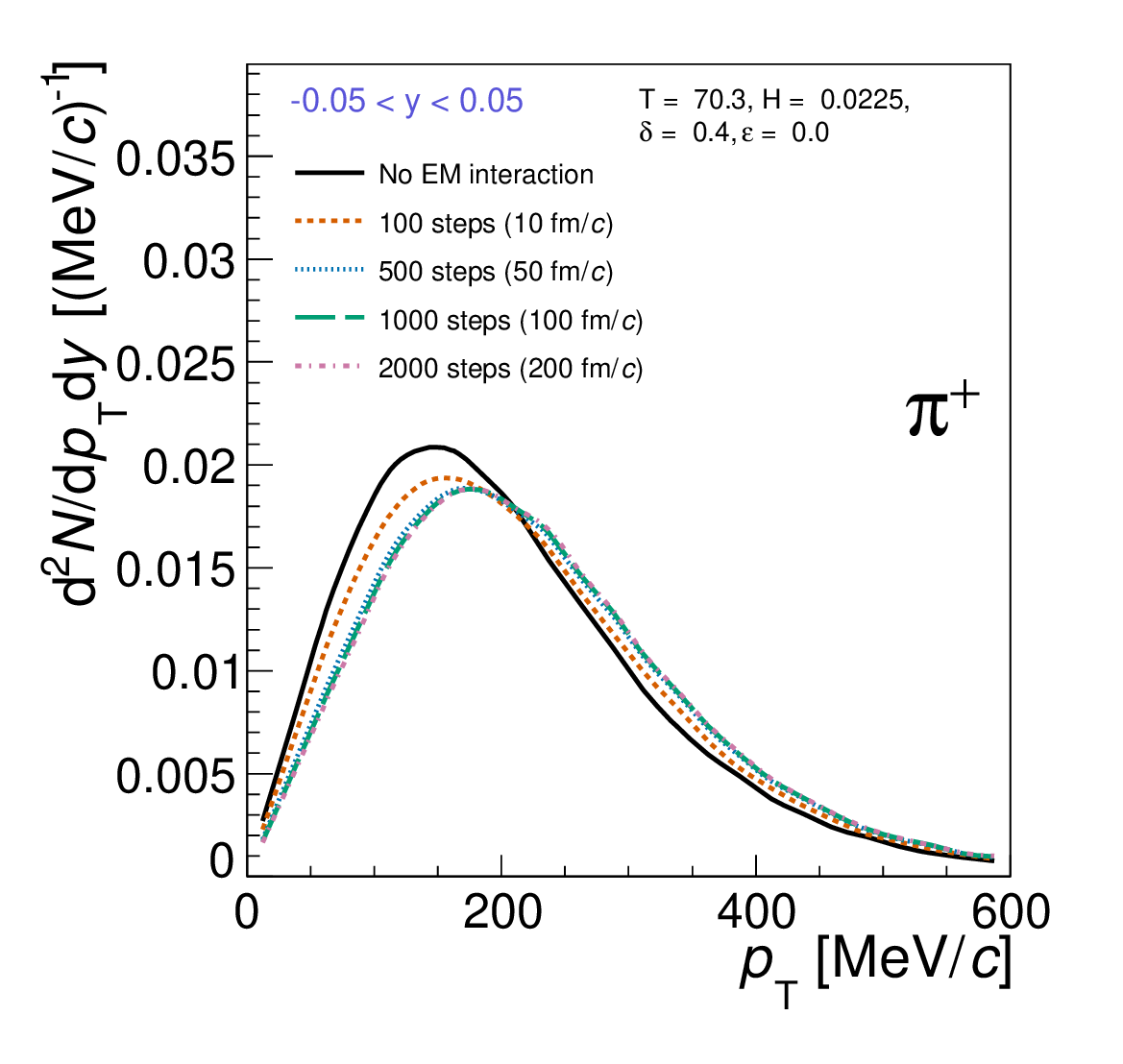}
  \includegraphics{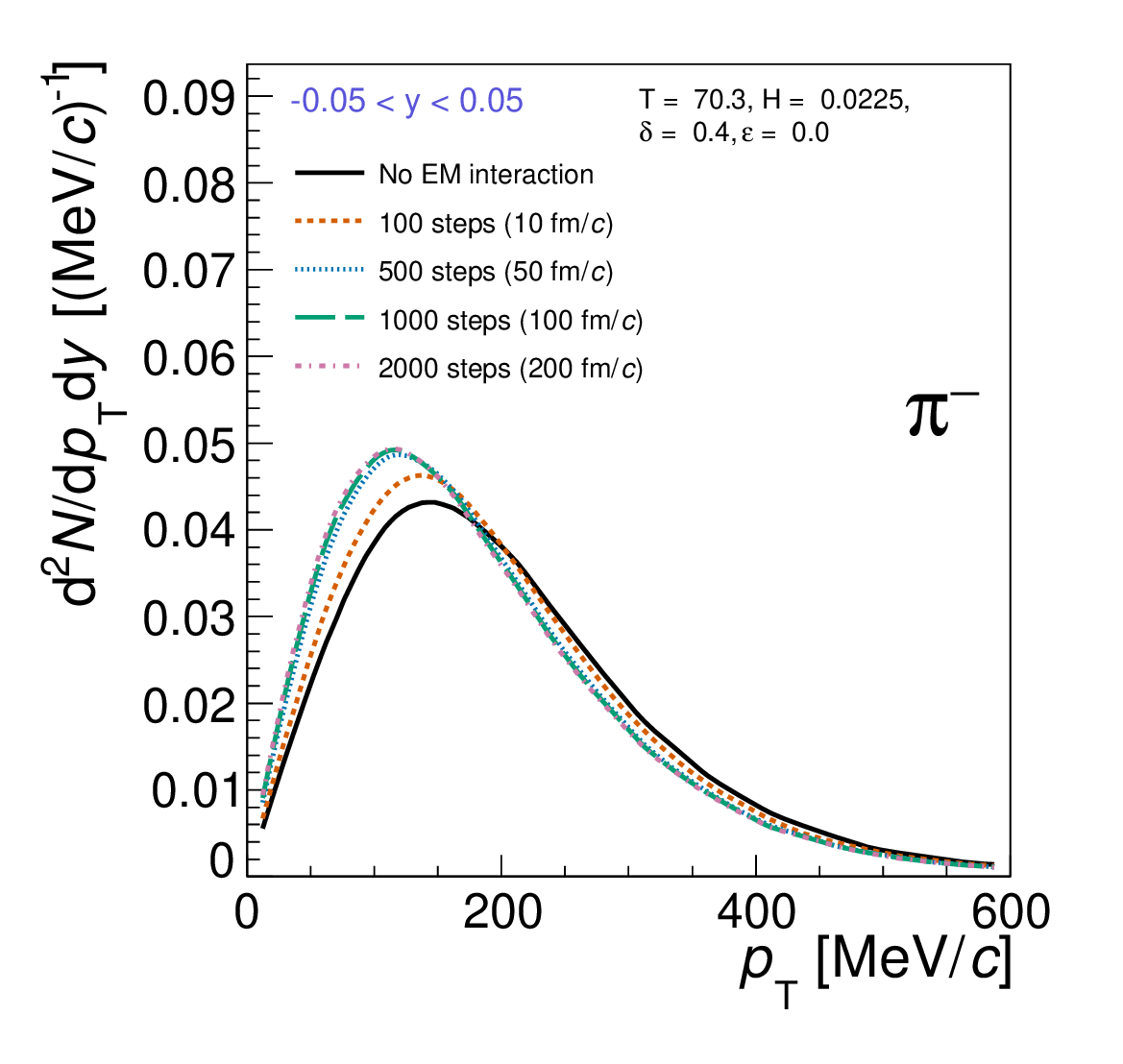}
}
\caption{
Transverse momentum spectra of $\pi^+$ (left panel) and $\pi^-$ (right panel) generated in THERMINATOR with parameters corresponding to $T=70.3~\mathrm{MeV}$ and without electromagnetic interaction as well as with it, simulated with varying numbers of time steps of equal lengths.
}
\label{fig:pt_steps_number}       
\end{figure*}

The dependence of the transverse momentum spectra on the total propagation time is shown in Fig. \ref{fig:pt_steps_number}.
The length of a time step is kept equal $0.1~\mathrm{fm}/c$ -- varying the number of such time steps changes the total time.
The line without electromagnetic interaction is obtained by setting zero time steps.
Without the electromagnetic interaction, the spectra of positively and negatively charged pions are the same.
Running the propagation for a finite time shifts the transverse momentum of negatively charged particles toward lower values and that of positively charged particles toward higher values.
For times up to $50~\mathrm{fm}/c$, the change in spectra is substantial. 
The change between $50~\mathrm{fm}/c$ and $200~\mathrm{fm}/c$ is already much smaller. 
At this time, the particles are so far away from each other that their further evolution contributes very little.
This shows that for further studies the propagation time of $50~\mathrm{fm}/c$ would be sufficient, although in the present work, $100~\mathrm{fm}/c$ is used as the default value.
On the other hand, such a propagation time \textit{after} the freeze-out is longer than a typical duration of hadronic transport simulations of a hot and dense medium created in heavy-ion collisions at few GeV (see, e.g., \cite{Galatyuk:2015pkq}). 

\begin{figure*}
\resizebox{0.99\textwidth}{!}{%
  \includegraphics{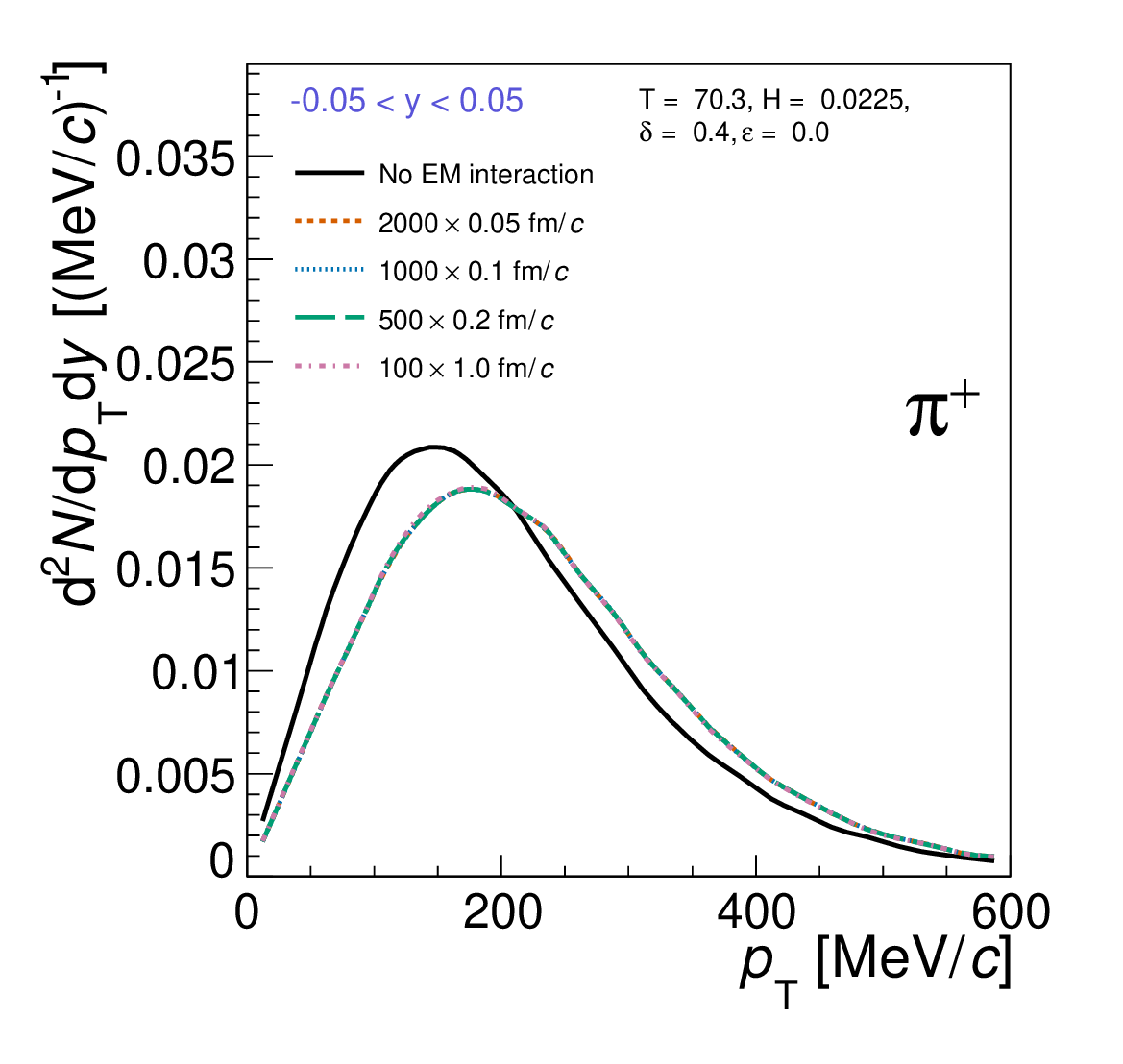}
  \includegraphics{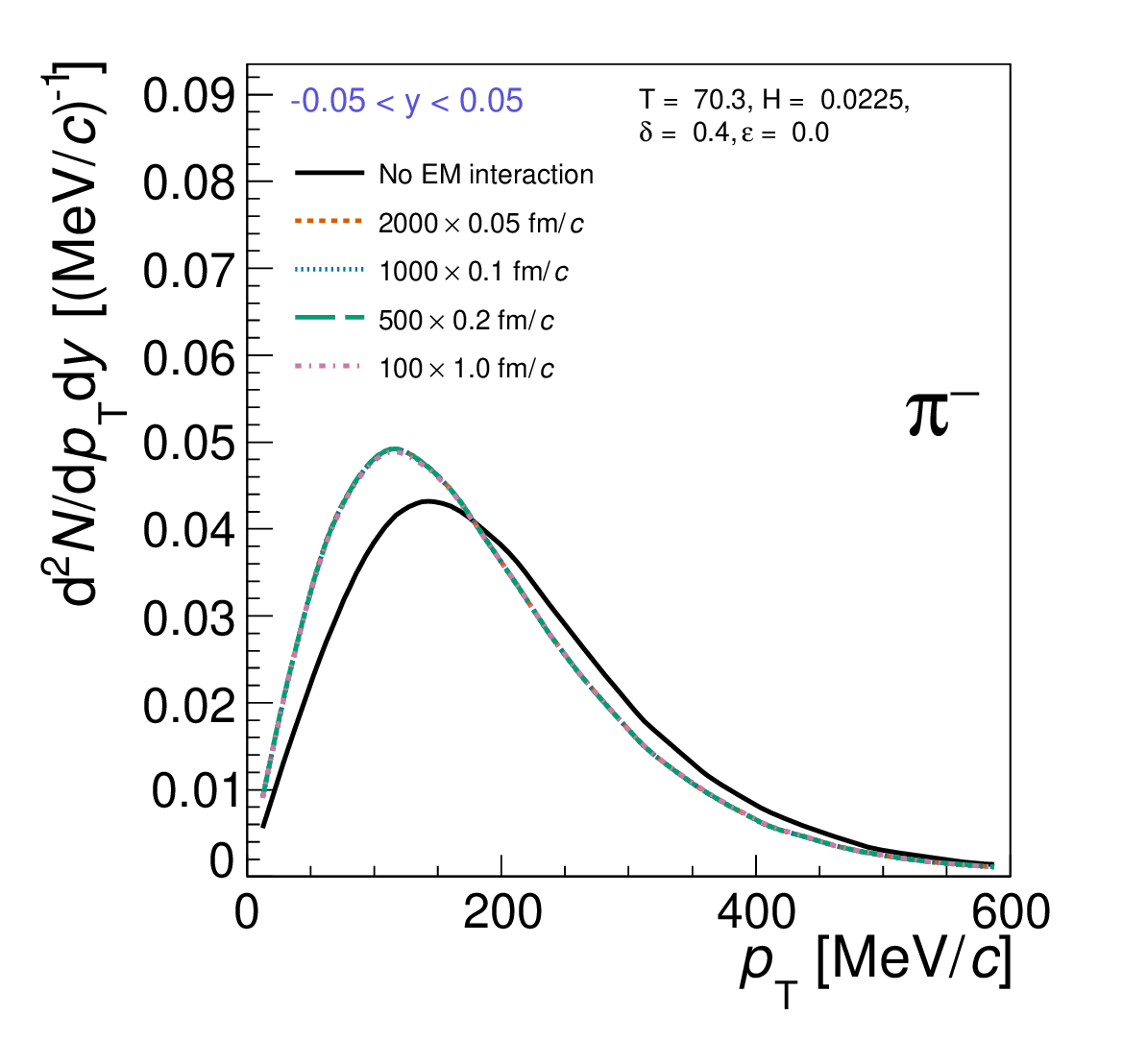}
}
\caption{
Transverse momentum spectra of $\pi^+$ (left panel) and $\pi^-$ (right panel) generated in THERMINATOR with parameters corresponding to $T=70.3~\mathrm{MeV}$ and with electromagnetic interaction simulated for $100~\mathrm{fm}/c$ divided into different numbers of time steps. 
The case without the EM interaction is added for reference.
}
\label{fig:pt_steps_length}
\end{figure*}

To check the numerical stability of the current implementation, a comparison has been made with varying time step lengths, as shown in Fig. \ref{fig:pt_steps_length}. 
The number of steps is chosen so that the total propagation time is $100~\mathrm{fm}/c$ in all cases.
The spectra are practically identical regardless of the step size, which confirms the stability.
For further studies, $1~\mathrm{fm}/c$-long steps would be sufficient, although this work uses $0.1~\mathrm{fm}/c$ as the default value.

\begin{figure*}
\resizebox{0.99\textwidth}{!}{%
  \includegraphics{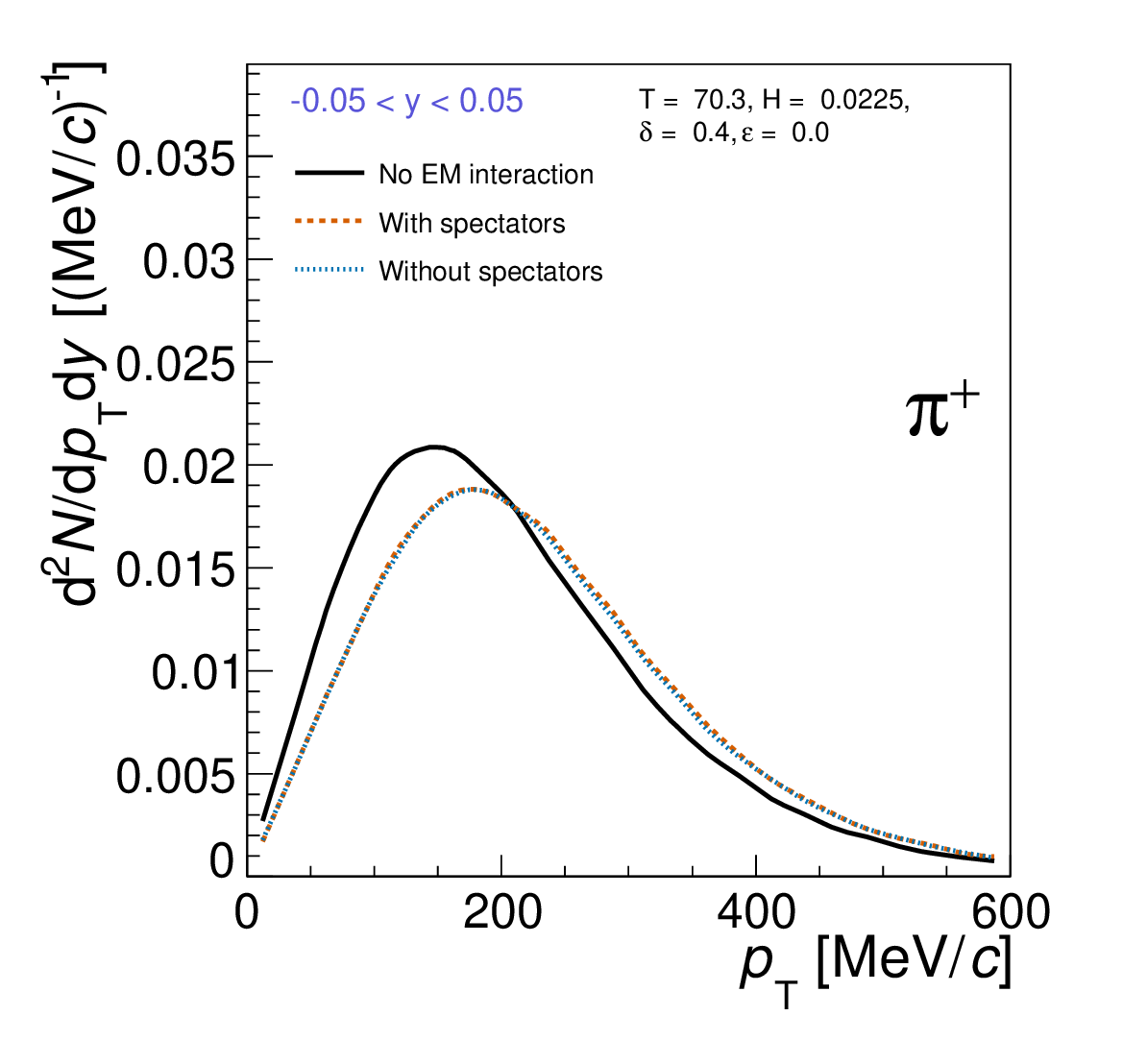}
  \includegraphics{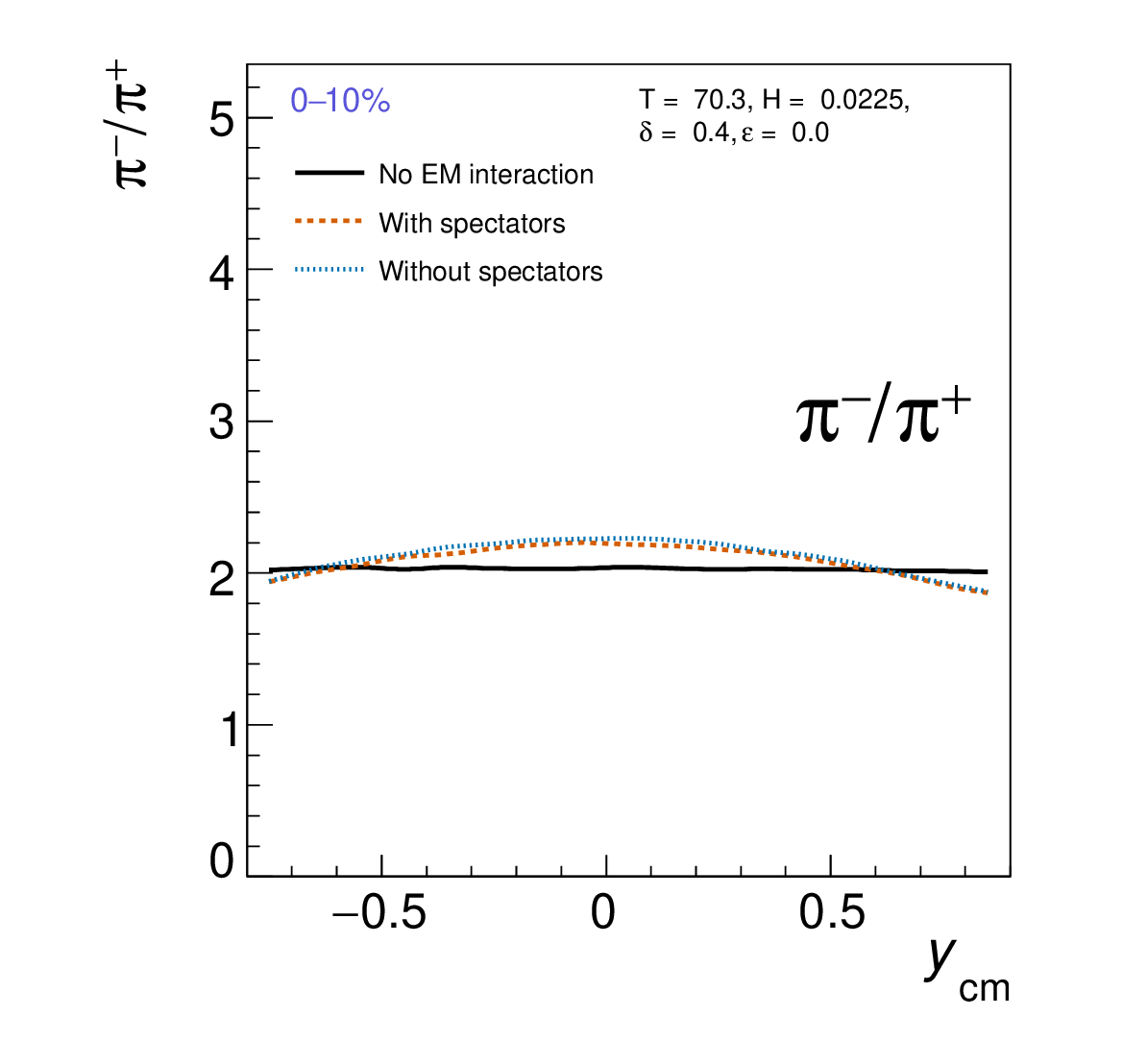}
}
\caption{
Transverse momentum of $\pi^+$ (left panel) and ratios of rapidity spectra of $\pi^-$ and $\pi^+$ (right panel) generated in THERMINATOR with parameters corresponding to $T=70.3~\mathrm{MeV}$ and with electromagnetic interaction simulated for $100~\mathrm{fm}/c$ in steps of $0.1~\mathrm{fm}/c$ with and without including spectator charges, as discussed in the text. 
The case without the EM interaction is added for reference.
}
\label{fig:spectators}
\end{figure*}

The effect of including spectator charges is shown in Fig. \ref{fig:spectators} as transverse momentum spectra of $\pi^+$ and ratios of rapidity spectra of $\pi^-$ and $\pi^+$.
In both representations the difference is non-zero but practically negligible.

\section{Comparison with Experimental Data}
\label{sec:data}
The results of the calculations presented here can be compared with data from Au+Au collisions at \sNN measured by HADES \cite{HADES:2020ver}.

In the past, the $\chi^2$ minimization in the SHM fit to particle yields has been thoroughly studied \cite{Motornenko:2021nds}.
Different minima were found, depending on how the emission of nuclear clusters is treated. 
Furthermore, for one of the possible prescriptions, which assumes nuclear coalescence rather than the thermal production of clusters, two degenerate minima were observed.

In the thermal model, the total particle yield increases with temperature.
To compensate for that and reproduce the experimentally observed yields, the size of the system has to be adjusted.
Therefore, freeze-out parameterizations with higher temperatures usually have smaller sizes and higher densities.
This in turn translates to higher initial distances and stronger electromagnetic interaction among particles.
Because of that, the numerical solver is applied to events generated with different sets of parameters adjusted to reproduce the HADES data.
In a previous work \cite{Harabasz:2022rdt}, only the two degenerate minima corresponding to the nuclear coalescence picture were considered.
However, to better capture the dependence of electromagnetic effects on system size, an additional set of parameters is considered here, corresponding to the thermal production of nuclear clusters, including the production and decay of excited states.
This parameterization happens to give the system size in between the two minima for nuclear coalescence.
Table \ref{tab:params} summarizes the values of all relevant parameters for these three cases.
\begin{table*}[t]
    \centering
    \begingroup
    \setlength{\tabcolsep}{13pt} 
    \renewcommand{\arraystretch}{1.2} 
    \begin{tabular}{|c|c|c|c|}
    \hline
    \hline
    Parameter & Coalescence, low $T$  & Coalescence, high $T$ & Thermal production \\
    \hline
    $T$ (MeV) & $49.6$ & $70.3$ & $63.1$ \\
    $R$ (fm) & $ 15.7 $ & $6.1$ & $9.3$ \\
    $\mu_B$ (MeV) & $776$ & $876$ & $782$ \\
    $\mu_S$ (MeV) & $123.4$ & $198.3$ & $145.7$ \\
    $\mu_{I_3}$ (MeV) & $-14.1$ & $-21.5$ & $-24.5$\\
    $\gamma_S$ & $0.16$ & $0.05$ & $0.04$ \\
    \hline
    \hline
    $H$ (GeV) & $0.01$ & $0.0225$ & $0.016$ \\
    $\delta$ & $0.2$ & $0.4$ & $0.4$ \\
    \hline
    \hline
    \end{tabular}
    \endgroup
    \caption{Upper part: thermodynamic parameters obtained from different fitting strategies to ratios of particle multiplicities measured in Au+Au collisions at \sNN. Lower part: Hubble-like expansion parameter $H$ and momentum-space longitudinal eccentricity $\delta$ obtained from fitting to the experimentally measured proton and pion spectra.}
    \label{tab:params}
\end{table*}

\begin{figure*}
\resizebox{0.99\textwidth}{!}{%
  \includegraphics{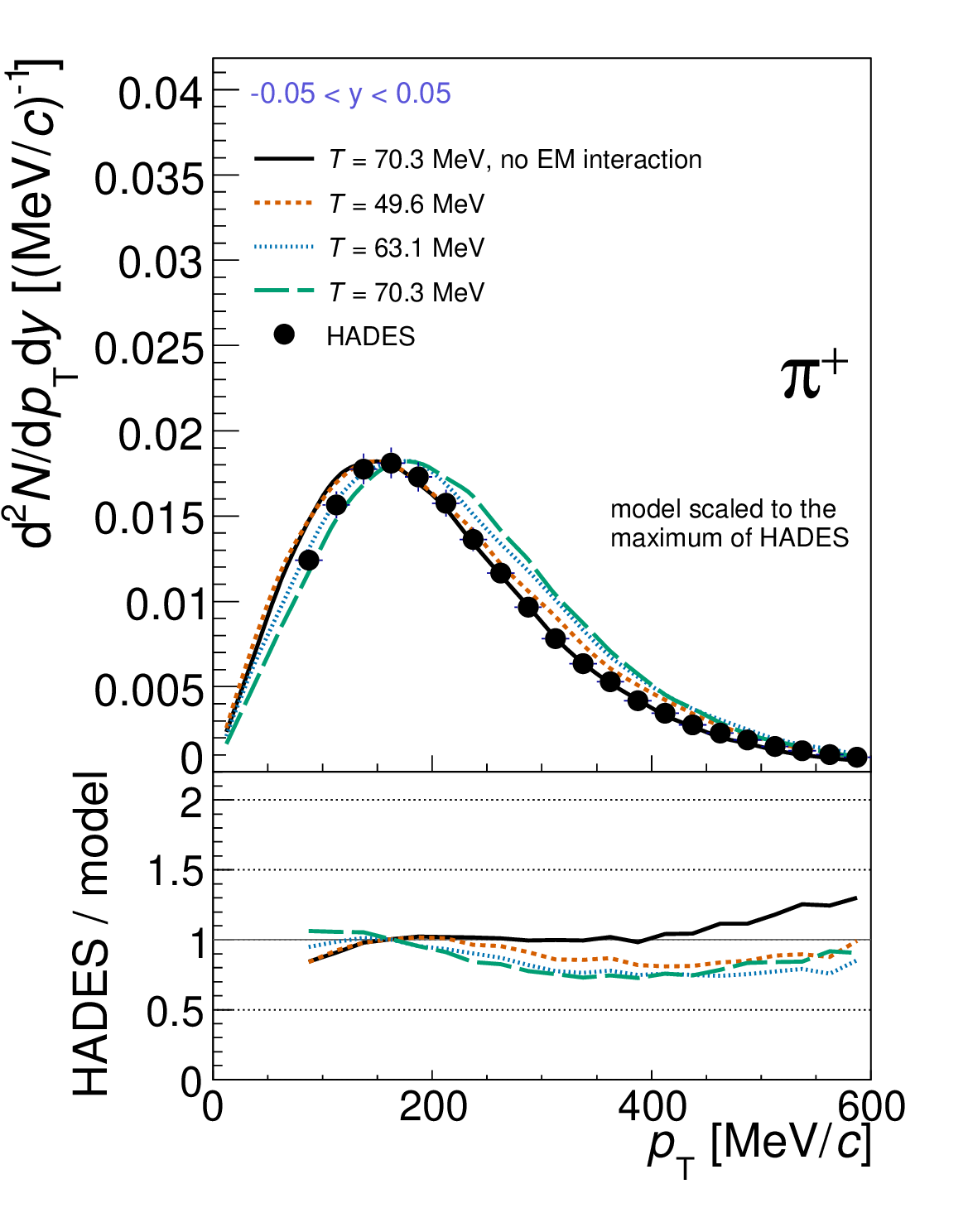}
  \includegraphics{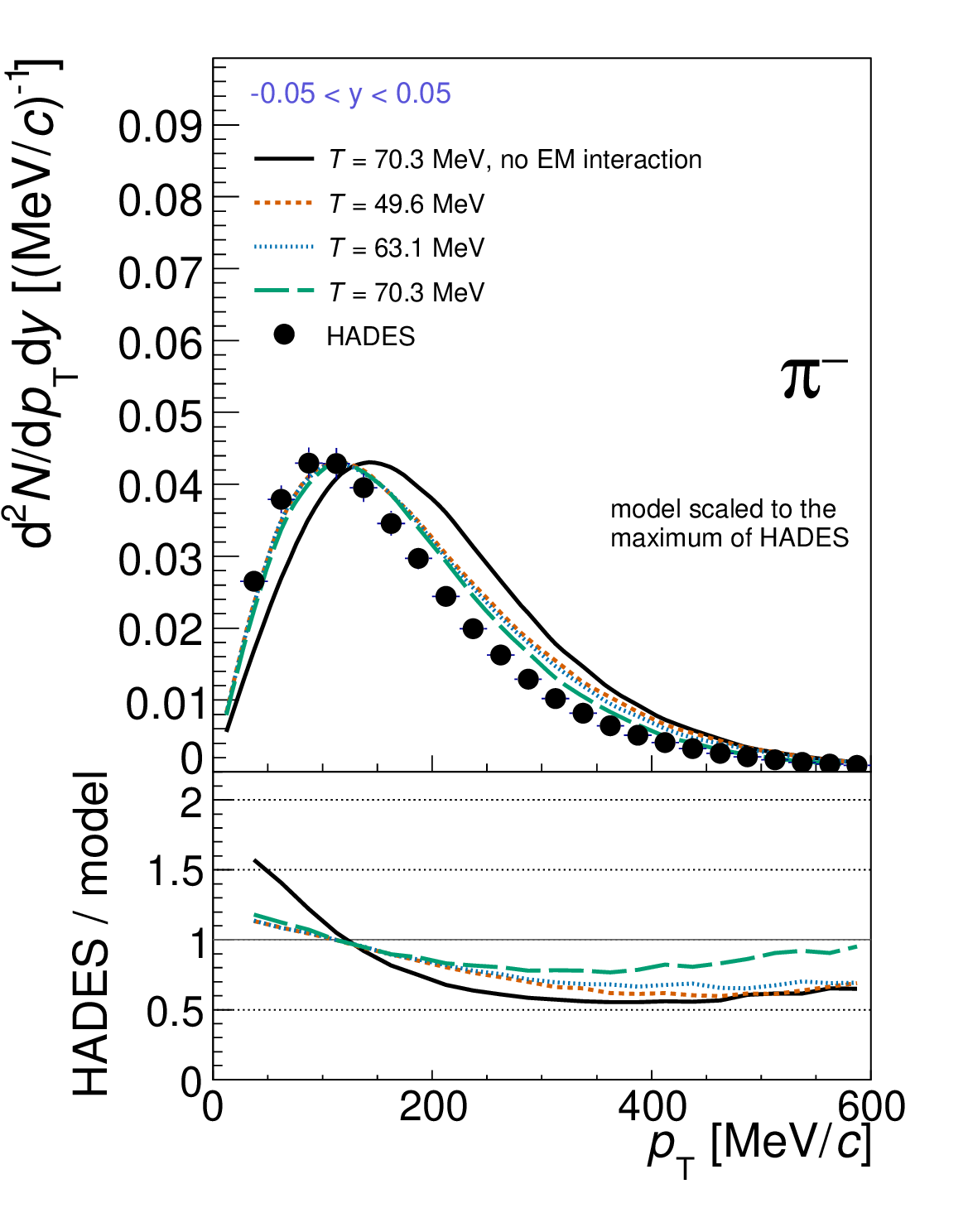}
}
\caption{
Transverse momentum spectra of $\pi^+$ (left panel) and $\pi^-$ (right panel) measured by HADES and generated in THERMINATOR with propagation in electromagnetic field and with three different parameter sets described in the text and in Table \ref{tab:params}.
For one of the parameter sets, a simulation without electromagnetic interaction is also shown for reference.
}
\label{fig:pt_case_data}
\end{figure*}

Fig. \ref{fig:pt_case_data} shows $p_\mathrm{T}$ spectra of charged pions at mid-rapidity, measured in the experiment (circles), compared to those generated with THERMINATOR with three different sets of parameters (lines).
The latter are distinguished by different temperature values from Table \ref{tab:params} as indicated in the figure legend.
Simulations have been performed for $100~\mathrm{fm}/c$ (after freeze-out) in steps of $0.1~\mathrm{fm}/c$.
For one of the parameter sets, with $T=70.3~\mathrm{MeV}$, a simulation without electromagnetic interaction is also shown for reference.
All of the spectra are scaled to the same maximum as the experimental data (separately for both pion charges) to highlight differences in shape.

For $\pi^+$, experimental data in the range $150<p_\mathrm{T}/(\mathrm{MeV}/c) <400$ are almost perfectly described by the model with $T=70.3~\mathrm{MeV}$ and \textit{no} electromagnetic interaction. 
Below $p_\mathrm{T}=150~\mathrm{MeV}/c$, the momenta in this calculation are too soft compared to the experimental data.
Including electromagnetic interaction shifts the transverse momentum to higher values.
The strength of the shift depends on the fireball size at the freeze-out and indirectly on the temperature, as discussed above.
The shift of an intermediate strength improves the agreement with the data at low $p_\mathrm{T}$, but above $150~\mathrm{MeV}/c$ any shift increases the discrepancy with the data.

For $\pi^-$, the situation is different.
Without electromagnetic interaction, the model momenta are much harder than the experimental ones.
Adding the interaction improves the agreement, but the size of the effect is not sufficient with any of the parameter sets. 
In addition, the difference between the spectra at different temperatures is much smaller than in the case of $\pi^+$.
A possible interpretation is that another, perhaps unrelated, effect makes the transverse momentum of both pion charges slightly too large compared to the experimental data.
If the momenta of both $\pi^+$ and $\pi^-$ without the electromagnetic interaction were softer than they are now, adding the interaction would possibly shift the spectra in the appropriate directions and improve the agreement with the data.

\begin{figure*}
\resizebox{0.99\textwidth}{!}{%
  \includegraphics{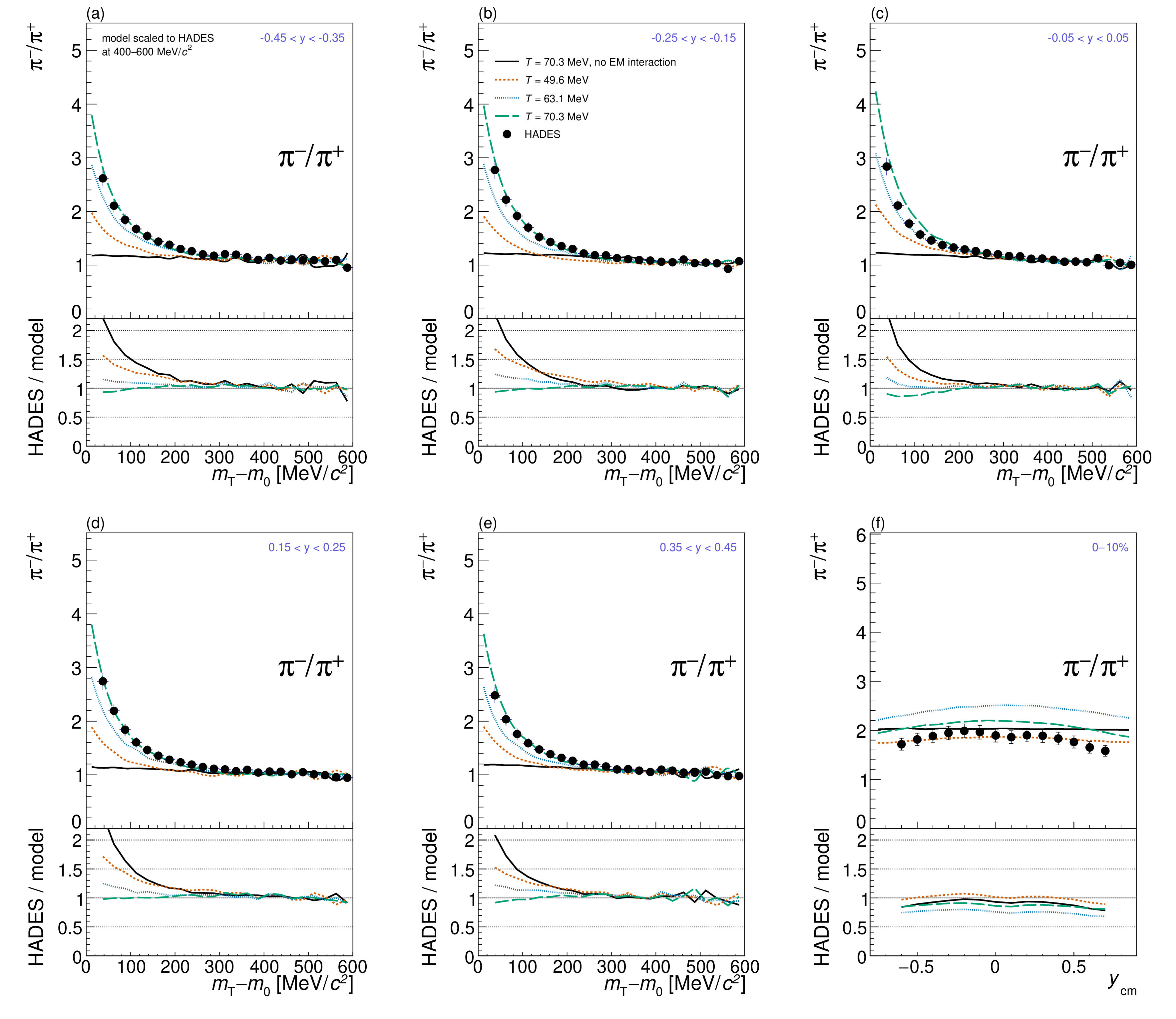}
}
\caption{Ratios of transverse mass (a-e) and rapidity distributions (f) of $\pi^-$ over $\pi^+$ measured by HADES and generated in THERMINATOR with propagation in electromagnetic field and with three different parameter sets described in the text and in Table \ref{tab:params}.
The transverse mass ratios in the model are scaled to have the same average as in experimental data in the range $400-600~\mathrm{MeV}/c^2$.
No extra scaling has been applied to rapidity ratios.
For one of the parameter sets, a simulation without electromagnetic interaction is also shown for reference.
}
\label{fig:mt_case_data}       
\end{figure*}

To isolate the charge-dependent effects of electromagnetic interactions from others that act similarly on $\pi^+$ and $\pi^-$, one can look at a ratio of spectra of both charges.
For transverse momentum, the dominant feature would be the varying positions of the maxima, already visible in Fig. \ref{fig:pt_case_data}, which would create a wave-like structure of such a ratio.
It makes ratios between the distributions of $m_\mathrm{T} - m_0$ (transverse minus rest mass) a more convenient choice, widely used in the literature.
In this representation, spectra for different rapidity slices are available \cite{HADES:2020ver}

Figs. \ref{fig:mt_case_data} (a)-(e) show a comparison of the ratios of the $m_\mathrm{T}-m_0$ spectra of $\pi^-$ and $\pi^+$ obtained from HADES data and from the same models as presented in Fig. \ref{fig:pt_case_data}.
Since the thermal parameters used here come from a $\chi^2$ minimization \cite{Motornenko:2021nds} and not from solving a closed system of equations, as in \cite{Harabasz:2020sei}, it is not guaranteed that the total pion yields are exactly reproduced by the model. 
Therefore, the model ratios are normalized to have the same average as the experimental data in the range $m_\mathrm{T}-m_0$ from 400 to 600 $\mathrm{MeV}/c^2$.

Without the EM interaction, the ratios are nearly flat for all rapidity slices. 
The experimental ratios increase with the decreasing transverse mass.
This trend is qualitatively followed by all the model calculations, and the effect is stronger for higher temperatures, that is, smaller system sizes
at the freeze-out.
For $T=70.3~\mathrm{MeV}$, the experimental shape of the ratio is reproduced very well.

Similarly like the transverse momentum, the longitudinal one changes, depending on the particle's charge.
This is reflected in the width of rapidity and is best seen in the ratio between the $\pi^-$ and $\pi^+$ distributions, as in Fig. \ref{fig:mt_case_data} (f).
While without the EM interaction, the rapidity distributions of both pion charges have the same shape in the thermal model, adding the interaction makes the rapidity of $\pi^-$ narrower than that of $\pi^+$, and the ratio forms a curved line.
This is confirmed by experimental data, although one can argue that the effect is too weak with all three parameter sets.
Furthermore, a little dip at mid-rapidity, visible in experimental data (albeit its size does not exceed experimental uncertainties), is not present in any of the model calculations.

\section{Summary and Discussion}
In this paper, a dynamic numerical model of electromagnetic interactions between particles produced in the THERMINATOR 2 event generator has been presented.
The robustness of the implementation has been demonstrated with systematic checks.
The most important observation is that the results are independent of the length of the time steps and the total duration of the simulation, both varied within reasonable ranges.
The simulation qualitatively reproduces the effects expected from the electromagnetic interaction of pions with the positively charged fireball.
This can be best seen in the transverse momentum representation.
$\pi^+$ have their momenta shifted to higher values, $\pi^-$ to lower.

Qualitatively, individual transverse momentum spectra of pions of both charges are not very well reproduced by the model, even with the electromagnetic interaction included.
This might be due to some other effect that acts on both charges in the same way and makes the momenta in the model higher than in the experiment.
It highlights the fact that transverse momentum spectra, featuring a clear maximum positioned at a finite $p_\mathrm{T}$ are much more challenging to reproduce than the nearly exponential $\frac{1}{m^2_\mathrm{T}}\frac{d^2N}{dm_\mathrm{T}dy}$, plotted over $m_\mathrm{T}-m_0$.
Assuming that these other effects cancel out when making a ratio of $\pi^-$ to $\pi^+$ as a function of $m_{T}-m_0$, the experimental data are very well reproduced in different rapidity slices by the model with relatively high temperature and small system size.
The preference for a higher freeze-out temperature is in line with the study of deuteron formation through coalescence, studied in the same thermal model framework \cite{Florkowski:2023uim}.

The effect of narrowing $\pi^-$ and broadening $\pi^+$ rapidity distributions is also qualitatively captured by the model.

Some further developments can be proposed.
One of them would be to reanalyze the experimental data under much tighter centrality constraints.
In this way, the azimuthal symmetric emission assumption, on which the model relies, would be followed more closely.
With the currently available data, one may reevaluate the input parameters of the Monte Carlo generator.
First, the pion yields used so far in SHM fits are based on the phase-space extrapolation that neglects the "Coulomb effect" \cite{HADES:2020ver}, but taking it into account modifies the yields \cite{HADES:2022mwn}.
Next, the grid search to find the optimal values of the fireball expansion parameters $H$ and $\delta$ can be done again using simulations that include the EM interaction.
The current work established that the simulation duration of $50~\mathrm{fm}/c$ with time steps of $1~\mathrm{fm}/c$ should be sufficiently accurate, so that such a grid search will be feasible.
A more realistic freeze-out hypersurface could be obtained from a hydrodynamic calculation. 
A promising development towards making hydrodynamics applicable at relatively low collision energies is the multiple fluid model; see, e.g., \cite{Karpenko:2024xla}.
A complete treatment of electromagnetic interaction, like the one presented here, might also be included in available hadronic transport models.
Finally, the current treatment can be extended to other data sets from few-GeV heavy-ion collisions.

\section*{Acknowledgments}
I would like to sincerely thank Wojciech Florkowski, Piotr Salabura and Ma{\l}gorzata Gumberidze for many fruitful discussions.
%
\bibliography{sn-bibliography}

@article{Cebra:2014sxa,
    author = "Cebra, D. and Brovko, S. G. and Flores, C. E. and Haag, B. A. and Klay, J. L.",
    title = "{Coulomb effect in Au+Au and Pb+Pb collisions as a function of collision energy}",
    eprint = "1408.1369",
    archivePrefix = "arXiv",
    primaryClass = "nucl-ex",
    month = "8",
    year = "2014"
}

@article{Benenson:1979cv,
    author = "Benenson, W. and Bertsch, G. and Crawley, G. M. and Kashy, E. and Nolen, J. A. and Bowman, H. and Ingersoll, J. G. and Rasmussen, J. O. and Sullivan, J. and Koike, M. and others",
    title = "{LOW-ENERGY PION PRODUCTION AT 0-degrees WITH HEAVY IONS FROM 125-MEV/NUCLEON TO 400-MEV/NUCLEON}",
    doi = "10.1103/PhysRevLett.43.683",
    journal = "Phys. Rev. Lett.",
    volume = "43",
    pages = "683--686",
    year = "1979"
}

@article{Nagamiya:1981sd,
    author = "Nagamiya, S. and Lemaire, M. C. and Moller, E. and Schnetzer, S. and Shapiro, G. and Steiner, H. and Tanihata, I.",
    title = "{Production of Pions and Light Fragments at Large Angles in High-Energy Nuclear Collisions}",
    doi = "10.1103/PhysRevC.24.971",
    journal = "Phys. Rev. C",
    volume = "24",
    pages = "971--1009",
    year = "1981"
}

@article{Sullivan:1982dm,
    author = "Sullivan, J. P. and Bistirlich, J. A. and Bowman, H. R. and Bossingham, R. and Buttke, T. and Crowe, K. M. and Frankel, K. A. and Martoff, C. J. and Miller, J. and Murphy, D. L. and others",
    title = "{STRONG COULOMB EFFECTS ON PIONS PRODUCED IN HEAVY ION COLLISIONS}",
    doi = "10.1103/PhysRevC.25.1499",
    journal = "Phys. Rev. C",
    volume = "25",
    pages = "1499--1517",
    year = "1982"
}

@article{Muentz:1998odc,
    author = "Muentz, C.",
    editor = "Jarczyk, Lucjan and Drozdz, S. and Magiera, A. and Machner, H.",
    collaboration = "E802, E866, KaoS",
    title = "{Coulomb effects in charged particle spectra from heavy ion collisions at AGS and SIS}",
    eprint = "nucl-ex/9807001",
    archivePrefix = "arXiv",
    journal = "Acta Phys. Polon. B",
    volume = "29",
    pages = "3253--3257",
    year = "1998"
}

@article{Wagner:1997sa,
    author = "Wagner, A. and Muntz, C. and Oeschler, H. and Sturm, C. T. and Barth, R. and Cieslak, M. and Debowski, M. and Grosse, E. and Koczon, P. and Mang, M. and others",
    title = "{Evidence for different freezeout radii of high-energy and low-energy pions emitted in Au + Au collisions at 1-A/GeV}",
    eprint = "nucl-ex/9712004",
    archivePrefix = "arXiv",
    reportNumber = "IKDA-97-40",
    doi = "10.1016/S0370-2693(97)01549-9",
    journal = "Phys. Lett. B",
    volume = "420",
    pages = "20--24",
    year = "1998"
}

@article{FOPI:2005tyo,
    author = "Hong, B. and others",
    collaboration = "FOPI",
    title = "{Charged pion production in 96-44-Ru + 96-44-Ru collisions at 400A and 1528A-MeV}",
    eprint = "nucl-ex/0501021",
    archivePrefix = "arXiv",
    doi = "10.1103/PhysRevC.71.034902",
    journal = "Phys. Rev. C",
    volume = "71",
    pages = "034902",
    year = "2005"
}

@article{E877:1999qdc,
    author = "Barrette, J. and others",
    collaboration = "E877",
    title = "{Proton and pion production in Au + Au collisions at 10.8A-GeV/c}",
    eprint = "nucl-ex/9910004",
    archivePrefix = "arXiv",
    reportNumber = "MG99-PHY02",
    doi = "10.1103/PhysRevC.62.024901",
    journal = "Phys. Rev. C",
    volume = "62",
    pages = "024901",
    year = "2000"
}

@article{NA44,
    author = "B{\o}ggild, H. and others",
    collaboration = "NA44",
    title = "{Coulomb effect in single particle distributions}",
    reportNumber = "CERN-PPE-96-002, CERN-PPE-96-2, CERN-PPE-96-02",
    doi = "10.1016/0370-2693(96)00114-1",
    journal = "Phys. Lett. B",
    volume = "372",
    pages = "339--342",
    year = "1996"
}

@article{Libbrecht:1979tu,
    author = "Libbrecht, K. G. and Koonin, S. E.",
    title = "{COULOMB DISTORTION OF PION SPECTRA FROM HEAVY ION COLLISIONS}",
    doi = "10.1103/PhysRevLett.43.1581",
    journal = "Phys. Rev. Lett.",
    volume = "43",
    pages = "1581--1584",
    year = "1979"
}

@article{Gyulassy:1980xb,
    author = "Gyulassy, M. and Kauffmann, S. K.",
    title = "{COULOMB EFFECTS IN RELATIVISTIC NUCLEAR COLLISIONS}",
    doi = "10.1016/0375-9474(81)90507-8",
    journal = "Nucl. Phys. A",
    volume = "362",
    pages = "503--533",
    year = "1981"
}

@article{BaoanLi:1995bb,
    author = "Li, Bao-An",
    title = "{Revisit of Coulomb effects on pi- / pi+ ratio in heavy ion collisions}",
    eprint = "nucl-th/9501001",
    archivePrefix = "arXiv",
    doi = "10.1016/0370-2693(95)00010-I",
    journal = "Phys. Lett. B",
    volume = "346",
    pages = "5--8",
    year = "1995"
}

@article{Baym:1996wk,
    author = "Baym, Gordon and Braun-Munzinger, Peter",
    editor = "Braun-Munzinger, P. and Specht, H. J. and Stock, R. and Stoecker, Horst",
    title = "{Physics of Coulomb corrections in Hanbury-Brown-Twiss interferometry in ultrarelativistic heavy ion collisions}",
    eprint = "nucl-th/9606055",
    archivePrefix = "arXiv",
    doi = "10.1016/S0375-9474(96)00363-6",
    journal = "Nucl. Phys. A",
    volume = "610",
    pages = "286C--296C",
    year = "1996"
}

@article{Barz:1997su,
    author = "Barz, H. W. and Bondorf, J. P. and Gaardhoje, J. J. and Heiselberg, H.",
    title = "{Coulomb effects on particle spectra in relativistic nuclear collisions}",
    eprint = "nucl-th/9711064",
    archivePrefix = "arXiv",
    reportNumber = "NORDITA-97-87-N",
    doi = "10.1103/PhysRevC.57.2536",
    journal = "Phys. Rev. C",
    volume = "57",
    pages = "2536--2546",
    year = "1998"
}

@article{Ayala:1997aa,
    author = "Ayala, Alejandro and Kapusta, Joseph I.",
    title = "{Coulomb effects on charged kaon distributions from Vlasov dynamics}",
    eprint = "hep-ph/9701401",
    archivePrefix = "arXiv",
    reportNumber = "NUC-MINN-96-15-T",
    doi = "10.1103/PhysRevC.56.407",
    journal = "Phys. Rev. C",
    volume = "56",
    pages = "407--411",
    year = "1997"
}

@article{Ayala:1998gu,
    author = "Ayala, Alejandro and Jeon, Sangyong and Kapusta, Joseph I.",
    title = "{Size of fireballs created in high-energy lead-lead collisions as inferred from Coulomb distortions of pion spectra}",
    eprint = "nucl-th/9807062",
    archivePrefix = "arXiv",
    reportNumber = "NUC-MINN-98-4-T",
    doi = "10.1103/PhysRevC.59.3324",
    journal = "Phys. Rev. C",
    volume = "59",
    pages = "3324--3328",
    year = "1999"
}

@article{Rybicki:2006qm,
    author = "Rybicki, Andrzej and Szczurek, Antoni",
    title = "{The Spectator Electromagnetic Effect on Charged Pion Spectra in Peripheral Ultrarelativistic Heavy-Ion Collisions}",
    eprint = "nucl-th/0610036",
    archivePrefix = "arXiv",
    doi = "10.1103/PhysRevC.75.054903",
    journal = "Phys. Rev. C",
    volume = "75",
    pages = "054903",
    year = "2007"
}

@article{Ozvenchuk:2019cve,
    author = "Ozvenchuk, V. and Rybicki, A. and Szczurek, A. and Marcinek, A. and Kie{\l}bowicz, M.",
    title = "{Spectator induced electromagnetic effects in heavy-ion collisions and space-time-momentum conditions for pion emission}",
    eprint = "1910.04544",
    archivePrefix = "arXiv",
    primaryClass = "nucl-th",
    doi = "10.1103/PhysRevC.102.014901",
    journal = "Phys. Rev. C",
    volume = "102",
    number = "1",
    pages = "014901",
    year = "2020"
}

@article{HADES:2020ver,
    author = "Adamczewski-Musch, J. and others",
    collaboration = "HADES",
    title = "{Charged-pion production in $\mathbf {Au+Au}$ collisions at $\sqrt{\mathbf {s}_{\mathbf {NN}}} = 2.4~{\mathbf {GeV}}$: HADES Collaboration}",
    eprint = "2005.08774",
    archivePrefix = "arXiv",
    primaryClass = "nucl-ex",
    doi = "10.1140/epja/s10050-020-00237-2",
    journal = "Eur. Phys. J. A",
    volume = "56",
    number = "10",
    pages = "259",
    year = "2020"
}

@article{HADES:2022mwn,
    author = "Adamczewski-Musch, J. and others",
    collaboration = "HADES",
    title = "{Impact of the Coulomb field on charged-pion spectra in few-GeV heavy-ion collisions}",
    eprint = "2202.12750",
    archivePrefix = "arXiv",
    primaryClass = "nucl-ex",
    doi = "10.1140/epja/s10050-022-00796-6",
    journal = "Eur. Phys. J. A",
    volume = "58",
    number = "9",
    pages = "166",
    year = "2022"
}

@article{Harabasz:2020sei,
    author = "Harabasz, Szymon and Florkowski, Wojciech and Galatyuk, Tetyana and Gumberidze, Ma{\l}gorzata and Ryblewski, Radoslaw and Salabura, Piotr and Stroth, Joachim",
    title = "{Statistical hadronization model for heavy-ion collisions in the few-GeV energy regime}",
    eprint = "2003.12992",
    archivePrefix = "arXiv",
    primaryClass = "nucl-th",
    doi = "10.1103/PhysRevC.102.054903",
    journal = "Phys. Rev. C",
    volume = "102",
    number = "5",
    pages = "054903",
    year = "2020"
}

@article{Harabasz:2022rdt,
    author = "Harabasz, Szymon and Ko{\l}a{\'s}, J{\k{e}}drzej and Ryblewski, Rados{\l}aw and Florkowski, Wojciech and Galatyuk, Tetyana and Gumberidze, Ma{\l}gorzata and Salabura, Piotr and Stroth, Joachim and Zbroszczyk, Hanna Paulina",
    title = "{Spheroidal expansion and freeze-out geometry of heavy-ion collisions in the few-GeV energy regime}",
    eprint = "2210.07694",
    archivePrefix = "arXiv",
    primaryClass = "nucl-th",
    doi = "10.1103/PhysRevC.107.034917",
    journal = "Phys. Rev. C",
    volume = "107",
    number = "3",
    pages = "034917",
    year = "2023"
}

@article{Lienard,
    author = "Li{\'e}nard, A.",
    title = "{Champ {\'e}lectrique et magn{\'e}tique produit par une charge {\'e}lectrique concentr{\'e}e en un point et anim{\'e}e d'un mouvement quelconque}",
    journal = "L'{\'E}clairage {\'E}lectrique",
    volume = "16",
    pages = "5--14, 53--59, 106--112",
    year = "1898"
}

@article{Wiechert,
    author = "Wiechert, E.",
    title = "{Elektrodynamische Elementargesetze}",
    doi = "10.1002/andp.19013090403",
    journal = "Ann. Phys.",
    volume = "309",
    number = "4",
    pages = "667--689",
    year = "1901"
}

@book{griffiths2023introduction,
    author = "Griffiths, David J.",
    title = "{Introduction to Electrodynamics}",
    edition = "5th",
    publisher = "Cambridge University Press",
    doi = "10.1017/9781009397735",
    isbn = "978-1-009-39775-9",
    year = "2023"
}

@article{Motornenko:2021nds,
    author = "Motornenko, Anton and Steinheimer, Jan and Vovchenko, Volodymyr and Stock, Reinhard and Stoecker, Horst",
    title = "{Ambiguities in the hadro-chemical freeze-out of Au+Au collisions at SIS18 energies and how to resolve them}",
    eprint = "2104.06036",
    archivePrefix = "arXiv",
    primaryClass = "hep-ph",
    doi = "10.1016/j.physletb.2021.136703",
    journal = "Phys. Lett. B",
    volume = "822",
    pages = "136703",
    year = "2021"
}

@article{Chojnacki:2011hb,
    author = "Chojnacki, Mikolaj and Kisiel, Adam and Florkowski, Wojciech and Broniowski, Wojciech",
    title = "{THERMINATOR 2: THERMal heavy IoN generATOR 2}",
    eprint = "1102.0273",
    archivePrefix = "arXiv",
    primaryClass = "nucl-th",
    doi = "10.1016/j.cpc.2011.11.018",
    journal = "Comput. Phys. Commun.",
    volume = "183",
    pages = "746--773",
    year = "2012"
}

@article{HADES:2017def,
    author = "Adamczewski-Musch, J. and others",
    collaboration = "HADES",
    title = "{Centrality determination of Au + Au collisions at 1.23A GeV with HADES}",
    eprint = "1712.07993",
    archivePrefix = "arXiv",
    primaryClass = "nucl-ex",
    doi = "10.1140/epja/i2018-12513-7",
    journal = "Eur. Phys. J. A",
    volume = "54",
    number = "5",
    pages = "85",
    year = "2018"
}

@article{Miller:2007ri,
    author = "Miller, Michael L. and Reygers, Klaus and Sanders, Stephen J. and Steinberg, Peter",
    title = "{Glauber modeling in high energy nuclear collisions}",
    eprint = "nucl-ex/0701025",
    archivePrefix = "arXiv",
    doi = "10.1146/annurev.nucl.57.090506.123020",
    journal = "Ann. Rev. Nucl. Part. Sci.",
    volume = "57",
    pages = "205--243",
    year = "2007"
}

@article{Loizides:2014vua,
    author = "Loizides, C. and Nagle, J. and Steinberg, P.",
    title = "{Improved version of the PHOBOS Glauber Monte Carlo}",
    eprint = "1408.2549",
    archivePrefix = "arXiv",
    primaryClass = "nucl-ex",
    doi = "10.1016/j.softx.2015.05.001",
    journal = "SoftwareX",
    volume = "1-2",
    pages = "13--18",
    year = "2015"
}

@article{Galatyuk:2015pkq,
    author = "Galatyuk, Tetyana and Hohler, Paul M. and Rapp, Ralf and Seck, Florian and Stroth, Joachim",
    title = "{Thermal Dileptons from Coarse-Grained Transport as Fireball Probes at SIS Energies}",
    eprint = "1512.08688",
    archivePrefix = "arXiv",
    primaryClass = "nucl-th",
    doi = "10.1140/epja/i2016-16131-1",
    journal = "Eur. Phys. J. A",
    volume = "52",
    number = "5",
    pages = "131",
    year = "2016"
}

@article{Florkowski:2023uim,
    author = "Florkowski, Wojciech and Salabura, Piotr and Witkowski, Nikodem and Ryblewski, Radoslaw",
    title = "{Deuteron Production in a Combined Thermal and Coalescence Framework for Heavy-ion Collisions in the Few-GeV Energy Regime}",
    eprint = "2312.13824",
    archivePrefix = "arXiv",
    primaryClass = "nucl-th",
    doi = "10.5506/APhysPolB.55.2-A2",
    journal = "Acta Phys. Polon. B",
    volume = "55",
    number = "2",
    pages = "2-A2",
    year = "2024"
}

@article{Karpenko:2024xla,
    author = "Karpenko, Iurii and Cimerman, Jakub and Huovinen, Pasi and Tomasik, Boris",
    title = "{Simulating collectivity in dense baryon matter with multiple fluids}",
    eprint = "2410.02473",
    archivePrefix = "arXiv",
    primaryClass = "nucl-th",
    doi = "10.1051/epjconf/202531606006",
    journal = "EPJ Web Conf.",
    volume = "316",
    pages = "06006",
    year = "2025"
}

\end{document}